\documentclass[twocolumn]{aastex701}

\usepackage{txfonts}

\usepackage{graphicx} 
\usepackage{natbib} 
\usepackage{enumerate}
\usepackage{xspace}
\usepackage{xcolor}
\usepackage{comment}

\shorttitle{}
\shortauthors{}

\begin{document}

\title{Discovery of Two Brown-dwarf Companions around LSPM J1534+1800 and LSPM J2043+0445 from the Subaru/IRD Strategic Program Combined with \textit{Gaia} Astrometry}

\correspondingauthor{Takuya Takarada}
\email{}

\author[0009-0006-9082-9171]{Takuya Takarada}
\affiliation{Astronomy Data Center, National Astronomical Observatory of Japan, 2-21-1 Osawa, Mitaka, Tokyo 181-8588, Japan}
    \affiliation{Astrobiology Center, 2-21-1 Osawa, Mitaka, Tokyo 181-8588, Japan}
    \email{takuya.takarada@nao.ac.jp}

\author[0000-0003-0115-547X]{Qier An}
    \affiliation{Department of Physics and Astronomy Johns Hopkins University, Baltimore, MD 21218, USA}
    \email{aan@ucsb.edu}

\author[0000-0002-6879-3030]{Taichi Uyama}
    \affiliation{Astrobiology Center, 2-21-1 Osawa, Mitaka, Tokyo 181-8588, Japan}
    \affiliation{National Astronomical Observatory of Japan, 2-21-1 Osawa, Mitaka, Tokyo 181-8588, Japan}
\email{taichi.uyama.astro@gmail.com}

\author[0000-0003-2630-8073]{Timothy D. Brandt}
    \affiliation{Space Telescope Science Institute, 3700 San Martin Drive, Baltimore, MD 21218, USA}
    \email{timothy.d.brandt@gmail.com}

\author[0000-0003-3618-7535]{Teruyuki Hirano}
    \affiliation{Astrobiology Center, 2-21-1 Osawa, Mitaka, Tokyo 181-8588, Japan}
    \email{hd17156b@gmail.com}

\author[0000-0003-4676-0251]{Yasunori Hori}
    \affiliation{Graduate School of Environmental Life, Natural Science and Technology, Okayama University, 3-1-1 Tsushimanaka, Kita-ku, Okayama, Okayama 700-8530, Japan}
    \email{yhori@okayama-u.ac.jp}

\author[0000-0003-2630-8073]{Hiroyuki Tako Ishikawa}\affiliation{Space Data Frontiers Research Center, Fujitsu Research, Fujitsu Limited, 4-1-1 Kamikodanaka, Nakahara-ku, Kawasaki, Kanagawa 211-8588, Japan}
    \email{ishikawa.h.tako@fujitsu.com}

\author[0000-0002-4677-9182]{Masayuki Kuzuhara}
    \affiliation{Astrobiology Center, 2-21-1 Osawa, Mitaka, Tokyo 181-8588, Japan}
    \affiliation{National Astronomical Observatory of Japan, 2-21-1 Osawa, Mitaka, Tokyo 181-8588, Japan}
    \email{masayuki.kuzuhara.work@gmail.com}

\author[0000-0002-8300-7990]{Masahiro Ogihara}
    \affiliation{State Key Laboratory of Dark Matter Physics, Tsung-Dao Lee Institute, Shanghai Jiao Tong University, 1 Lisuo Road, Shanghai 201210, People’s Republic of China}
    \affiliation{School of Physics and Astronomy, Shanghai Jiao Tong University, 800 Dongchuan Road, Shanghai 200240, People’s Republic of China}
        \email{ogihara@sjtu.edu.cn}
        
\author[0000-0001-6181-3142]{Takayuki Kotani}
    \affiliation{Astrobiology Center, 2-21-1 Osawa, Mitaka, Tokyo 181-8588, Japan}
    \affiliation{National Astronomical Observatory of Japan, 2-21-1 Osawa, Mitaka, Tokyo 181-8588, Japan}
    \affiliation{Department of Astronomical Science, The Graduate University for Advanced Studies, SOKENDAI, 2-21-1Osawa, Mitaka, Tokyo 181-8588, Japan}
        \email{t.kotani@nao.ac.jp}

\author[0000-0002-5051-6027]{Masashi Omiya}
\affiliation{Astrobiology Center, NINS, 2-21-1 Osawa, Mitaka, Tokyo 181-8588, Japan}
\affiliation{National Astronomical Observatory of Japan, NINS, 2-21-1 Osawa, Mitaka, Tokyo 181-8588, Japan}
    \email{omiya.masashi@nao.ac.jp}

\author[0000-0002-7972-0216]{Hiroki Harakawa}
\affiliation{Department of Science, National Museum of Nature and Science, 4-1-1 Amakubo, Tsukuba, Ibaraki 305-0005, Japan}
    \email{a5104089@gmail.com}

\author[0000-0002-9294-1793]{Tomoyuki Kudo}
\affiliation{Subaru Telescope, National Astronomical Observatory of Japan, 650 North A`oh$\bar{o}$k$\bar{u}$ Place, Hilo, HI  96720, USA}
    \email{kudotm@naoj.org}

\author[0000-0001-9326-8134]{Jun Nishikawa}
\affiliation{National Astronomical Observatory of Japan, NINS, 2-21-1 Osawa, Mitaka, Tokyo 181-8588, Japan}
\affiliation{Astrobiology Center, NINS, 2-21-1 Osawa, Mitaka, Tokyo 181-8588, Japan}
    \email{jun.nishikawa@nao.ac.jp}

\author[0000-0001-8033-5633]{Bun'ei Sato}
\affiliation{Department of Earth and Planetary Sciences, School of Science, Tokyo Institute of Technology, 2-12-1 Ookayama, Meguro-ku, Tokyo 152-8551, Japan}
    \email{satobn@eps.sci.titech.ac.jp}

\author[0000-0002-6510-0681]{Motohide Tamura}
    \affiliation{Astrobiology Center, 2-21-1 Osawa, Mitaka, Tokyo 181-8588, Japan}
\affiliation{Department of Astronomy, Graduate School of Science, The University of Tokyo, 7-3-1 Hongo, Bunkyo-ku, Tokyo 113-0033, Japan}
        \email{motohide.tamura@abc-nins.jp}

\author[0000-0002-5627-5471]{Charles Beichman}
    \affiliation{NASA Exoplanet Science Institute, 1200 E. California Blvd., Pasadena, CA 91125, USA}
    \affiliation{Infrared Processing and Analysis Center, California Institute of Technology, 1200 E. California Blvd., Pasadena, CA 91125, USA}
    \email{charles.a.beichman@jpl.nasa.gov}
\author[0000-0002-1493-300X]{Thomas Henning}
    \affiliation{Max-Planck-Institut f\"{u}r Astronomie, K\"{o}nigstuhl 17, 69117 Heidelberg, Germany}
    \email{henning@mpia.de}
\author[0000-0001-8345-593X]{Markus Janson}
    \affiliation{Department of Astronomy, Stockholm University, AlbaNova University Center, SE-10691, Stockholm, Sweden}
    \email{markus.janson@astro.su.se}
\author[0000-0002-8895-4735]{Dimitri Mawet}
    \affiliation{Department of Astronomy, California Institute of Technology, 1200 E. California Blvd., Pasadena, CA 91125, USA}
    \affiliation{Jet Propulsion Laboratory, California Institute of Technology, 4800 Oak Grove Dr., Pasadena, CA 91109, USA}
    \email{dmawet@astro.caltech.edu}

\author[0000-0002-7405-3119]{Thayne Currie}
 \affiliation{Subaru Telescope, National Astronomical Observatory of Japan, 650 North A`oh$\bar{o}$k$\bar{u}$ Place, Hilo, HI  96720, USA}
\affiliation{Department of Physics and Astronomy, University of Texas-San Antonio, San Antonio, TX, USA}
    \email{currie@naoj.org}

\author[0000-0002-4909-5763]{Akihiko Fukui}
\affiliation{Komaba Institute for Science, The University of Tokyo, 3-8-1 Komaba, Meguro, Tokyo 153-8902, Japan}
    \email{afukui@g.ecc.u-tokyo.ac.jp}

\author[0000-0002-8607-358X]{Yui Kasagi}
\affiliation{Department of Astronomy, Graduate School of Science, Kyoto University, Kitashirakawa Oiwake-cho, Sakyo-ku, Kyoto 606-8502, Japan}
    \email{kasagi@kusastro.kyoto-u.ac.jp}

\author[0000-0002-5486-7828]{Eiichiro Kokubo}
    \affiliation{Division of Science, National Astronomical Observatory of Japan, 2-21-1 Osawa, Mitaka, Tokyo 181-8588, Japan}
    \email{kokubo.eiichiro@nao.ac.jp}

\author[0000-0003-2310-9415]{Vigneshwaran Krishnamurthy}
\affiliation{Astronomical Institute, Graduate School of Science, Tohoku
University, 6-3 Aoba, Aramaki, Aoba-ku, Sendai, Miyagi 980-8578, Japan}
    \email{vigneshwaran7993@gmail.com}

\author[0000-0003-2815-7774]{Jungmi Kwon}
\affiliation{Department of Astronomy, Graduate School of Science, The University of Tokyo, 7-3-1 Hongo, Bunkyo-ku, Tokyo 113-0033, Japan}
    \email{kwon.jungmi@astron.s.u-tokyo.ac.jp}
    
\author[0000-0001-8511-2981]{Norio Narita}
    \affiliation{Komaba Institute for Science, The University of Tokyo, 3-8-1 Komaba, Meguro, Tokyo 153-8902, Japan}
    \affiliation{Astrobiology Center, 2-21-1 Osawa, Mitaka, Tokyo 181-8588, Japan}
    \affiliation{Instituto de Astrof\'{i}sica de Canarias, 38205 La Laguna, Tenerife, Spain}
     \email{narita@g.ecc.u-tokyo.ac.jp}
   
\author[0000-0002-2383-1216]{Yuji Matsumoto}
    \affiliation{Graduate School of Science, Kobe University, 1-1 Rokkodaicho, Nada-ku, Kobe 657-8501, Japan}
    \email{yuji.matsumoto.ep@gmail.com}

\author{Takuma Serizawa}
\affiliation{Institute of Engineering, Tokyo University of Agriculture and Technology, 2-24-16, Nakacho, Koganei, Tokyo, 184-8588, Japan}
\affiliation{National Astronomical Observatory of Japan, NINS, 2-21-1 Osawa, Mitaka, Tokyo 181-8588, Japan}
    \email{serizawa@go.tuat.ac.jp}

\author[0000-0003-3860-6297]{Huan-Yu Teng}
\affiliation{National Astronomical Observatory of Japan, 2-21-1 Osawa, Mitaka, Tokyo 181-8588, Japan}
\affiliation{National Astronomical Observatories, Chinese Academy of Sciences, 20A Datun Road, Chaoyang District, Beijing, China}
\affiliation{Korea Astronomy and Space Science Institute, 776 Daedeok-daero, Yuseong-gu, Daejeon 34055, Republic of Korea}
    \email{hyteng@bao.ac.cn}

\author{Akitoshi Ueda}
\affiliation{National Astronomical Observatory of Japan, NINS, 2-21-1 Osawa, Mitaka, Tokyo 181-8588, Japan}
    \email{a.ueda@nao.ac.jp}

\author[0000-0002-6618-1137]{Jerry W. Xuan}
\altaffiliation{51 Pegasi b Fellow}
\affiliation{Department of Physics, University of California, Santa Barbara, CA 93106, USA}
\email{jxuan@ucsb.edu}

\begin{abstract}
We report the discovery of two brown-dwarf companions orbiting M5V dwarfs, LSPM J1534+1800 and LSPM J2043+0445 (hereafter J1534 and J2043), identified through a joint analysis of radial-velocity (RV) measurements from the Subaru/IRD and astrometric data from \textit{Gaia}.
From joint orbital fits, we derive companion masses of ${41.7}_{-5.2}^{+11}~ M_{\rm Jup}$ and ${31.2}_{-5.0}^{+8.8}~ M_{\rm Jup}$, and semi-major axes of ${3.49}_{-0.23}^{+0.65}$ au and ${2.87}_{-0.15}^{+0.25}$ au for J1534 B and J2043 B, respectively.
We also conducted high-contrast imaging observations of J1534 with Keck/NIRC2 in the $L’$ band, which resulted in a non-detection, consistent with the presence of a brown dwarf-mass companion at a small orbital separation.
The companions add to the population of 14 brown dwarfs at separations of 1--5 au around late-type M dwarfs, consistent with such systems being relatively common.
The two companions share similar properties in terms of host star characteristics, companion masses, and semi-major axes, while exhibiting markedly different orbital eccentricities of ${0.620}^{+0.069}_{-0.033}$ and ${0.063}^{+0.032}_{-0.015}$ for J1534 B and J2043 B, respectively.
Together with previously known systems, these results suggest that brown dwarf companions around M dwarfs may span an eccentricity range similar to that observed around solar-type stars.
\end{abstract}


\section{Introduction} \label{sec:intro}
Substellar companions around M dwarfs have been detected over a wide range of orbital separations.
Close-in companions ($<$ 1 au) have mainly been discovered through radial-velocity (RV) and transit surveys \citep[e.g.,][]{Artigau2021_TOI-1278B}, while wide companions ($>$ 10 au) have been identified via direct imaging \citep[e.g.,][]{Currie2023PPVII}.
Meanwhile, companions at intermediate separations of 1--10 au remain relatively poorly explored.
Direct imaging is generally insensitive to such small angular separations, particularly for faint late-type M dwarfs, and RV observations alone often suffer from limited observational time span.
These limitations make it difficult to fully constrain orbital parameters for companions at separations of 1--10 au.

Astrometry provides a powerful and complementary method for probing this intermediate separation regime.
In particular, combining RV measurements with astrometric data---and direct imaging, when available---enables the determination of orbital inclinations and true companion masses, thereby overcoming the intrinsic limitations of each technique \citep[e.g.,][]{An2025}.
The advent of high-precision astrometry from the \textit{Gaia} mission \citep{Gaia_2018_DR2_main} has opened a new window for detecting and characterizing such systems.

In this paper, we present the discovery of brown dwarf companions orbiting late-type M dwarfs, LSPM J1534+1800 (hereafter J1534) and LSPM J2043+0445 (hereafter J2043), by combining RV measurements and astrometric data.
Both J1534 and J2043 were identified as targets that could host massive companions based on long-term RV trends detected in monitoring observations carried out within the Subaru/IRD Strategic Program (IRD-SSP\footnote{See “Search for Planets like Earth around Late-M Dwarfs: Precise Radial Velocity Survey with IRD (PI: B. Sato),” 2018, Subaru Strategic Program proposal (\url{https://www.naoj.org/Science/SACM/Senryaku/IRD_180520235849.pdf}).}).
In addition, their \textit{Gaia} DR3 astrometric solutions exhibit large re-normalized unit weight errors (RUWE $>$ 1.4), further supporting this possibility.
\citet{Uyama_2023_IRDCompanion} conducted high-contrast imaging observations with Keck/NIRC2, observing J1534 in the $K'$ band and J2043 in the $L'$ band, but did not detect any companions.
This implies that the companions are located at a relatively small orbital separation.
Motivated by these indications, we conducted additional RV monitoring starting in 2025 and combined the RV data with \textit{Gaia} astrometry.
We also carried out new high-contrast imaging observations for J1534 in the $L'$ band to further constrain the presence of companions.
This enables us to derive the companion mass and orbital parameters, leading to the detection of brown dwarf mass companions.

This paper is structured as follows.
Section 2 describes the fundamental properties of the host stars.
In Section 3, we present the observations and analysis for RV and imaging.
Section 4 reports the results of RV measurements, the joint fit with astrometric data, and the imaging observation.
In Section 5, we discuss the implications of our results, including the prospects for direct imaging detection and the properties of brown dwarf companions around late-type M dwarfs.
Finally, Section 6 summarizes our findings.

\section{Stellar properties}  \label{sec:stellar_prop}
For the host-star characterization, we adopted the atmospheric abundance of J2043 from \citet{Ishikawa_2022_abundance}.
The atmospheric parameters of J1534 were newly derived in this work using the same line-by-line abundance analysis framework \citep{Ishikawa_2022_abundance,Ikuta2025}.
For the analysis of J1534, we used template spectra constructed from IRD observations following \citet{Hirano_2020_IRDPipeline}.
Equivalent widths (EWs) of molecular and atomic lines were measured and compared with those from synthetic spectra computed under the assumption of one-dimensional local thermodynamic equilibrium.
We first determined the effective temperature ($T_{\rm{eff}}$) using FeH molecular lines in the Wing-Ford band (990--1020 nm).
We then derived elemental abundances for Na, Mg, Ca, Ti, Cr, Mn, Fe, and Sr from atomic lines through line-by-line EW fitting.

We next analyzed the spectral energy distributions (SEDs) of J2043 and J1534 to estimate their effective temperatures ($T_{\rm{eff}}$) and radii ($R_{s}$). 
The SEDs of both J2043 and J1534 are based on the photometric measurements from the catalog of \textit{Gaia} DR3 \citep[$G_{\rm{BP}}$ and $G_{\rm{RP}}$;][]{2023A&A...674A...1G}, 2MASS \citep[$J$, $H$, $K_{\rm{s}}$;][]{Skrutskie_2006_2MASS}, and WISE \citep[$W1$ and $W2$;][]{2010AJ....140.1868W}, which are summarized in Table \ref{tab:stellar_para}.
We fitted BT-Settl model spectra \citep{Allard_2015_BTSettl} to the SEDs using our custom-made software program \texttt{PySPISED} (Kuzuhara et al. in prep.).
The models and the filter response curves were downloaded from Spanish Virtual Observatory\footnote{\url{https://svo.cab.inta-csic.es}} \citep{Rodrigo_2012_SVO_filter,Rodrigo_2020_SVO,Rodrigo_2024_SVO}. 
Using \texttt{emcee} \citep{2013PASP..125..306F}, \texttt{PySPISED} performs Bayesian inference with the Markov Chain Monte Carlo (MCMC) method and produces the posterior distributions of $T_{\rm{eff}}$ and $s = (R_{s}/d)^2$, where $d$ is the distance to the target. 
The measurements of the log surface gravity ($\log g$) are not used in any analysis in this paper, and the metallicity measurements were obtained from the high-resolution spectra taken with IRD. Nevertheless, we treated $\log{g}$ and metallicity ([M/H]) as free parameters in the fits because they can correlate with other stellar parameters, affecting the uncertainties in $T_{\rm eff}$ and $s$.
We used 32 walkers to sample $T_{\rm{eff}}$, $\log{g}$, $s$, [M/H], and photometric jitter, with 100,000 steps per walker, corresponding to approximately 80 times the longest integrated autocorrelation time. 
As a result, we inferred the $T_{\rm{eff}}$ of J1534 and J2043 to be 2948$^{+12}_{-24}$ and 2895$^{+20}_{-24}$ K (median $\pm$ 1$\sigma$), respectively. 
In addition, the radii of J1534 and J2043 were estimated to be 0.179$^{+0.003}_{-0.001}$ and 0.211$^{+0.003}_{-0.002}$ $R_{\odot}$ (median $\pm$ 1$\sigma$), respectively, based on the $s$ values obtained from MCMC and the parallaxes from \textit{Gaia} DR3 Non-Single-Star (NSS) solutions.

We also derived the stellar radius and mass using the empirical relations of \citet{2015ApJ...804...64M} and \citet{Mann_2019_Mass}.
As input parameters, the apparent $K_{\rm{s}}$-band magnitudes $K_{\rm{s}} = 9.713\ {\rm and}\ 9.136$ mag were adopted for J1534 and J2043 from the 2MASS catalog, and the distances were derived in Gaia DR3 NSS.
Uncertainties in the derived parameters were evaluated by Monte Carlo simulations.
As a result, we obtained masses and radii of $0.1408 \pm 0.0034\,M_{\rm{\odot}}$ and $0.1720 \pm 0.0050\,R_{\rm{\odot}}$ for J1534, and $0.1641\pm 0.0041\,M_{\rm{\odot}}$ and $0.1895\pm0.0055\,R_{\rm{\odot}}$ for J2043, respectively.

J1534 and J2043 are present in the M-dwarf catalog of \cite{2016ApJ...821...93N}, who derived photometric rotation periods of 130 and 108 days, respectively.
Both periods are assigned a grade of U, indicating possible or uncertain detections.
The slow rotation periods suggest ages of several Gyr \citep{Engle+Guinan_2023}.
The relationship between period and age is weak at these ages and rotations, making a precise age determination difficult.
Galactic kinematics provide similarly weak age constraints, and are consistent with ages of several Gyr for both stars \citep{2009A&A...501..941H,2016ApJ...821...93N}.

A summary of the stellar properties is presented in Table \ref{tab:stellar_para}.
The stellar radii were estimated using two independent methods, SED fitting and empirical relations, and the results are consistent within 2 $\sigma$.
We took the average of these independent measurements for each object and determined the radii of J1534 and J2043 to be 0.176$^{+0.007}_{-0.008}$ and 0.192$^{+0.022}_{-0.024}$ $R_{\rm{\odot}}$, respectively.
We then determined the uncertainties to fully cover the $1\sigma$ ranges of all individual measurements.
Table \ref{tab:stellar_para} provides the luminosities of J1534 and J2043 calculated from the $T_{\rm{eff}}$ and radius measurements through the Stefan-Boltzmann law with the solar $T_{\rm{eff}}$ of 5772 K \citep{Prvsa_2016_SunUnit}. In addition, we derived the densities of J1534 and J2043 from the masses and radii determined above (see Table \ref{tab:stellar_para}).

\begin{table*}[]
\centering
\caption{Stellar parameters of J1534 and J2043}{
    \begin{tabular}{lcccc}
        \hline
        \hline
        Parameter & J1534 & Reference\tablenotemark{a} & J2043& Reference\tablenotemark{a} \\
        \hline
 RA (J2000.0) & $15^{\mathrm h}34^{\mathrm m}50.81^{\mathrm s}$ & \textit{Gaia} DR3 & $20^{\mathrm h}43^{\mathrm m}23.87^{\mathrm s}$ & \textit{Gaia} DR3 \\
 Dec. (J2000.0) & $+18^\circ00'12.45''$ & \textit{Gaia} DR3 & $+04^\circ45'55.20''$ & \textit{Gaia} DR3 \\
 $\mu_{\mathrm{RA}}\cos{\delta}$ (mas yr$^{-1}$) & $-205.699\pm0.053$ & \textit{Gaia} DR3 & $446.319\pm0.183$ & \textit{Gaia} DR3 \\
 $\mu_{\mathrm{Dec}}$ (mas yr$^{-1}$) & $-336.312\pm0.056$ & \textit{Gaia} DR3 & $-145.517\pm0.157$ & \textit{Gaia} DR3 \\
 $\varpi$ (mas) & 58.5047 $\pm$ 0.0595 & \textit{Gaia} DR3 & 66.45 $\pm$ 0.17 & \textit{Gaia} DR3 \\
 $\varpi_{\mathrm{NSS}}$ (mas) & $58.406 \pm 0.037$ &  \textit{Gaia} DR3 NSS & $64.941 \pm 0.026$~ &  \textit{Gaia} DR3 NSS \\
 RUWE  & 2.556 &  \textit{Gaia} DR3  & 10.151 &  \textit{Gaia} DR3 \\
 $B_{\rm{P}}$ (mag) & $15.9231\pm0.0040 $ & \textit{Gaia} DR3 & $15.6260 \pm 0.0038$ & \textit{Gaia} DR3 \\
 $R_{\rm{P}}$ (mag) & $12.5646 \pm 0.0041$ & \textit{Gaia} DR3 & $12.1771 \pm 0.0039$ & \textit{Gaia} DR3 \\
 $J$ (mag) & $10.595\pm0.022$ & 2MASS & $10.083\pm0.025$ & 2MASS \\
 $H$ (mag) & 10.010 $\pm$ 0.020 & 2MASS & $9.482 \pm 0.023$ & 2MASS \\
 $K_{\rm{s}}$ (mag) & $9.713\pm0.019$ & 2MASS & $9.136\pm0.021$ & 2MASS \\
 $W1$ (mag) & 9.534 $\pm$ 0.022 & WISE & $8.928\pm0.023$ & WISE \\
 $W2$ (mag) &  9.324 $\pm$ 0.019 & WISE & $8.748\pm0.021$ & WISE \\
 Spectral type & M5$\pm$0.3 & \citet{Koizumi_2018_Mdwarf} &  M4.5$\pm$0.6 & \citet{Koizumi_2018_Mdwarf}\\
 $T_{\rm{eff}}$ ($K$) & 2948$^{+12}_{-24}$ & This work & $2895^{+20}_{-24}$ & This work \\
 $M_{\rm s}$ ($M_{\rm{\odot}}$) & $0.1408 \pm 0.0034$ & This work & $0.1641 \pm 0.0041$ & This work \\
 $R_{\rm s}$ ($R_{\rm{\odot}}$) & 0.176$^{+0.007}_{-0.008}$  & This work & 0.192$^{+0.022}_{-0.024}$ & This work \\
 $\rho_{\rm s}$ ($\rho_\odot$) & 25.9$^{+3.9}_{-3.0}$ & This work & $23.2^{+11.4}_{-6.5}$ & This work \\
 $L_{\rm bol}$ (10$^{-3}$ $L_{\rm{\odot}}$) & 2.09$^{+0.19}_{-0.20}$ & This work & $2.32^{+0.57}_{-0.54}$  & This work \\
 $[\rm{Fe/H}]$ & $-0.24 \pm 0.24$ & This work & $0.39 \pm 0.38$ & \citet{Ishikawa_2022_abundance}\\
 $[\rm{Na/H}]$ & $-0.12\pm0.26$ & This work & $0.41\pm0.49$ & \citet{Ishikawa_2022_abundance}\\
 $[$Mg/H$]$ & $-0.14\pm0.39$ & This work & $0.27\pm0.51$ & \citet{Ishikawa_2022_abundance}\\
 $[$Ca/H$]$ & $-0.09\pm0.23$ & This work & $0.29\pm0.35$ & \citet{Ishikawa_2022_abundance}\\
 $[$Ti/H$]$ & $0.09\pm0.36$ & This work &  $0.75\pm0.76$ & \citet{Ishikawa_2022_abundance}\\
 $[$Cr/H$]$ & $-0.09\pm0.16$ & This work &  $0.33\pm0.34$ & \citet{Ishikawa_2022_abundance}\\
 $[$Mn/H$]$ & $-0.03\pm0.31$ & This work & $0.41\pm0.59$ & \citet{Ishikawa_2022_abundance}\\
 $[$Sr/H$]$ & $0.01\pm0.39$ & This work & $0.42\pm0.39$  & \citet{Ishikawa_2022_abundance} \\
        \hline
    \end{tabular}}
    \tablenotetext{a}{Gaia DR3: \citet{2023A&A...674A...1G}, Gaia DR3 non-single-star (NSS): \citet{GaiaDR3NSS},  2MASS: \citet{Skrutskie_2006_2MASS}, WISE: \citet{2010AJ....140.1868W}.}
    \label{tab:stellar_para}
\end{table*}

\section{Observations and data} \label{sec:obs}

\subsection{Subaru/IRD}

We observed J1534 and J2043 using Subaru/IRD \citep{IRD_Kotani_2018} between April 2019 and August 2025.
Initially, both targets were intensively observed during the 2019 IRD-SSP campaign, and significant RV variability was identified.
Additional observations were therefore conducted starting in 2020.

The exposure times were set to 300--1200 s, and the signal-to-noise ratio (S/N) ranged from 19 to 79 around 1000 nm.
All stellar spectra were obtained simultaneously with the laser frequency comb (LFC) spectra, which were used as the wavelength reference for precise RV measurements.
The extractions of one-dimensional spectra from the raw images were performed following the same procedures as described in previous IRD papers \citep[e.g.,][]{Kuzuhara_2018_SPIE,Hirano_2020_IRDPipeline,Harakawa_2022_Ross508}.

RVs were derived using the pipeline developed by \citet{Hirano_2020_IRDPipeline}, in which the observed spectra are forward-modeled using a stellar template spectrum and theoretical telluric spectra.
Each spectral order was divided into 108-pixel segments, and the RVs measured from these segments were combined using a weighted mean to obtain the final RV for each exposure.

During the observations in July 2025, the LFC inadvertently operated at a higher intensity than usual, leading to an increased number of saturated segments compared to typical observations.
When the instrumental profile (IP) cannot be determined due to the saturation of the comb spectra, the IPs for those segments are estimated using the IPs derived from neighboring segments.
Consequently, if a large number of segments are unusable, the accuracy of the IP determination can be degraded, potentially introducing offsets or systematic errors in the derived RVs.
To assess the impact of this effect, we re-derived the RVs by excluding the segments in which the LFC spectra were saturated during this period.
We found that this could introduce an offset of up to 5 m s$^{-1}$ relative to the RVs determined using the standard procedure.
This offset is sufficiently small compared to the RV semi-amplitudes detected for J1534 and J2043, and is comparable to the typical measurement uncertainties; therefore, its impact on our results is negligible.
Accordingly, in the following section, we adopt the RVs derived using the standard procedure.
The mean-subtracted RVs and uncertainties are summarized in Tables \ref{tab:rv_J1534} and \ref{tab:rv_J2043}.

\subsection{Keck/NIRC2}

\cite{Uyama_2023_IRDCompanion} conducted Keck/NIRC2 high-contrast imaging with the pyramid wavefront sensor \citep[pyWFS;][]{Bond2020_PyWFS_Keck} to search for companions indicated by the observed RV trends. 
They observed J2043 in deep $L'$-band imaging for substellar-mass companions and J1534 in shallow $K'$-band imaging for stellar companions.
The post-processed results of the J2043 and J1534 observations were presented in \cite{Uyama_2023_IRDCompanion}, which resulted in non-detections. In this study we present follow-up deeper NIRC2 observations of the J1534 system searching for a substellar-mass companion.

We obtained Keck/NIRC2 $L'$-band data of J1534 on 2024 March 27 UT, using a laser guide star. PyWFS \citep{Bond2020_PyWFS_Keck}, which had been used in previous NIRC2 observations of the IRD-SSP trend targets \citep{Uyama_2023_IRDCompanion, Uyama2025_J1446}, was unavailable and only the Shack-Hartmann wavefront sensor was available at that time. 
After dropping poor AO-performance data, we obtained a total integration time of 1005 seconds (15 seconds/frame $\times$ 67 frames) with a field rotation of $\sim130.9$ degrees. The Gaussian-fitted full width at half maximum (FWHM) of the unsaturated stellar point spread function (PSF) is measured at $\approx8.3~{\rm pix}$, or $\approx$83 mas \citep[$9\farcs971\pm0\farcs004\ \mathrm{mas\ pix^{-1}}$;][]{Service_2016_NIRC2}.

We followed the same strategy for data reduction as \cite{Uyama2025_J1446}, utilizing {\tt pyKLIP} \citep{pyKLIP} for angular differential imaging post-processing \citep[ADI;][]{Marois2006_ADI} to search for faint companions around the central star by subtracting stellar halo and speckles. For the {\tt pyklip} parameters, we adopted a Karhunen-Lo$\grave{\rm e}$ve \citep[KL;][]{KLIP} mode of 10, annuli=2, and movement=1 for the final output.

\section{Results} 
\subsection{Radial velocity measurements}
During the first two years of observations, we captured the curvature of the RV variations, and the most recent observations revealed a variation with an amplitude of approximately 2 km s$^{-1}$.
This large RV amplitude suggests the presence of a massive companion.

To examine whether the observed RV variations could be attributed to a spectroscopic binary or stellar activity, we analyzed the spectral line profiles following the method described by \citet{Harakawa_2022_Ross508}.
We measured the full width at half maximum (FWHM) as an indicator of line width and dV as an indicator of line-profile asymmetry.
No significant correlations were found between the RVs and either these diagnostics.
For J1534, the correlations were $r=0.12$ with $p=0.63$ for RV versus FWHM and $r=-0.01$ with $p=0.96$ for RV versus dV.
For J2043, the corresponding values were $r=-0.04$ with $p=0.80$ and $r=0.00$ with $p=0.99$, respectively.
These results disfavor stellar activity or contamination from an unresolved stellar companion as the origin of the RV variations.

\begin{deluxetable}{lcc}
     \tablewidth{0pt}
    \tablecaption{Radial Velocity (RV) Measurements of J1534 \label{tab:rv_J1534}
}
    \tablehead{\colhead{JD-2450000 (days)} & \colhead{RV (m\,s$^{-1}$)} &  \colhead{$\sigma_{\textrm{RV}}$ (m\,s$^{-1}$)}}
    \startdata
8591.993937 & 242.23 & 2.89 \\
8626.924905 & 262.78 & 6.30 \\
8626.932211 & 243.28 & 6.20 \\
8626.935887 & 245.83 & 6.44 \\
8626.939698 & 253.54 & 6.09 \\
8626.943737 & 243.65 & 6.10 \\
8626.947521 & 250.85 & 6.06 \\
8652.933518 & 242.51 & 4.72 \\
8652.940838 & 253.81 & 4.64 \\
8652.948165 & 249.70 & 4.69 \\
8736.741303 & 228.90 & 5.50 \\
8736.752155 & 229.49 & 7.84 \\
8896.128434 & 178.94 & 5.78 \\
8896.139295 & 163.24 & 5.87 \\
8896.150145 & 191.70 & 5.12 \\
9411.756696 & $-$957.83 & 6.48 \\
9597.148261 & $-$1916.42 & 6.33 \\
10863.924498 & $-$606.19 & 10.00 \\
\enddata
   
\end{deluxetable}

\begin{deluxetable}{lcc}
     \tablewidth{0pt}
    \tablecaption{Radial Velocity (RV) Measurements of J2043 \label{tab:rv_J2043}
}
    \tablehead{\colhead{JD-2450000 (days)} & \colhead{RV (m\,s$^{-1}$)} &  \colhead{$\sigma_{\textrm{RV}}$ (m\,s$^{-1}$)}}
    \startdata
8593.126970  & 239.17  & 2.24  \\
8627.085755  & 297.24  & 4.46  \\
8627.089423  & 297.30  & 4.48  \\
8627.093104  & 290.48  & 4.50  \\
8627.096780  & 298.03  & 4.51  \\
8627.100462  & 288.71  & 4.40  \\
8653.005321  & 317.33  & 3.48  \\
8653.012648  & 313.09  & 3.18  \\
8653.019955  & 314.36  & 3.10  \\
8657.041643  & 324.71  & 2.99  \\
8657.049541  & 324.40  & 2.87  \\
8680.952379  & 349.68  & 2.77  \\
8680.960867  & 355.99  & 2.76  \\
8771.750752  & 467.00  & 3.05  \\
8771.760435  & 460.15  & 3.05  \\
8776.838539  & 470.10  & 5.16  \\
8776.848228  & 462.32  & 3.32  \\
8776.857897  & 456.52  & 3.28  \\
8777.787053  & 463.63  & 3.04  \\
8777.797890  & 458.51  & 3.26  \\
9013.025005  & 619.22  & 2.84  \\
9013.034685  & 625.26  & 2.81  \\
9013.044358  & 620.94  & 2.83  \\
9013.054038  & 621.11  & 2.80  \\
9321.128420  & 591.36  & 2.73  \\
9321.137951  & 586.35  & 2.82  \\
10836.895539  & $-$1182.82  & 4.24  \\
10860.969660  & $-$1221.12  & 8.00  \\
10860.976598  & $-$1215.52  & 5.27  \\
10862.976541  & $-$1203.22  & 4.34  \\
10862.983741  & $-$1210.05  & 4.26  \\
10864.985282  & $-$1212.70  & 7.66  \\
10864.992462  & $-$1208.99  & 10.19  \\
10894.832757  & $-$1229.56  & 4.29  \\
10894.845813  & $-$1228.97  & 4.39  \\
\enddata
   
\end{deluxetable}

\subsection{RV $+$ Gaia Proper-motion orbital fit}
\label{sec:orbit_fit}

Using the IRD RV data together with the \textit{Gaia} DR3 astrometric acceleration solution \citep{2023A&A...674A...1G}, we performed joint orbital fits for J2043 B and J1534 B. The seven-parameter astrometric acceleration (ACC) solution from \textit{Gaia} DR3 reports proper-motion derivatives of J2043 to be $\dot{\mu}_{\alpha*} = -2.452 \pm 0.070$~mas\,yr$^{-2}$ in right ascension and $\dot{\mu}_{\delta} = 7.710 \pm 0.050$~mas\,yr$^{-2}$ in declination, with a correlation coefficient $\rho(\dot{\mu}_{\alpha*},\dot{\mu}_{\delta}) = 0.220$, measured over the \textit{Gaia} DR3 time baseline \citep{2023A&A...674A...1G,GaiaDR3NSS}. For J1534, the nine-parameter astrometric solution provides both acceleration (proper-motion derivative) and jerk (second derivative) terms: $\dot{\mu}_{\alpha*} = 0.765 \pm 0.113$~mas\,yr$^{-2}$ and $\dot{\mu}_{\delta} = -2.999 \pm 0.119$~mas\,yr$^{-2}$, with a correlation $\rho(\dot{\mu}_{\alpha*},\dot{\mu}_{\delta}) = -0.043$, along with jerk components $\ddot{\mu}_{\alpha*} = -9.652 \pm 0.776$~mas\,yr$^{-3}$ and $\ddot{\mu}_{\delta} = 12.297 \pm 0.651$~mas\,yr$^{-3}$, with $\rho(\ddot{\mu}_{\alpha*},\ddot{\mu}_{\delta}) = 0.554$.

Since neither companion is spatially resolved in the NIRC2 imaging described in Section~\ref{sec: NIRC2} \citep{Uyama_2023_IRDCompanion}, we performed the orbital fits using only the IRD radial velocities and \textit{Gaia} DR3 astrometric acceleration solutions, carried out with a modified version of \texttt{orvara}\footnote{The modified version of the code is publicly available at \url{https://github.com/t-brandt/orvara}.}\citep{orvara}. 
The modifications are described in detail by \citet{An2026_nss}, which presents a version of \texttt{orvara} that ingests the \textit{Gaia} DR3 NSS acceleration and, where present, jerk coefficients directly into the joint likelihood, together with radial velocities, relative astrometry, and the HGCA proper-motion anomaly, through a dedicated input format for NSS solutions. That work also updates the code for current Python environments and releases it publicly; a further version adapted to \textit{Gaia} DR4 is planned once DR4 becomes available. 
We adopt a single-companion model for the orbital fit. Because J2043 possesses a seven-parameter NSS acceleration solution rather than the standard five-parameter astrometric fit used by the Hipparcos-Gaia Catalog of Accelerations \citep[HGCA;][]{hgca}, we constructed a custom input catalog that replaces the HGCA entries with the NSS astrometric quantities and injected it into a modified \texttt{orvara} pipeline. Similarly, J1534 has a nine-parameter NSS solution that additionally includes jerk (second proper-motion derivative) terms; we extended the \texttt{orvara} likelihood to incorporate these higher-order derivatives using the same custom-catalog framework. \citet{An2025} compared eleven \textit{Gaia} DR3 astrometric acceleration solutions and found that the reported uncertainties are systematically underestimated; following their recommendation, we inflated the acceleration (and, for J1534, the jerk) uncertainties by a factor of two in our fits. For J2043, the parallax from the seven-parameter NSS fit ($\varpi_{\mathrm{NSS}} = 64.941 \pm 0.026$~mas) is both considerably more precise than and differs by $\sim$1.5~mas from the value in the standard five-parameter \textit{Gaia} DR3 source catalog ($\varpi_{\mathrm{source}} = 66.455 \pm 0.175$~mas); we therefore adopted the NSS parallax throughout. For J1534, we likewise adopted the nine-parameter NSS parallax ($\varpi_{\mathrm{NSS}} = 58.406 \pm 0.037$~mas).

For the primary-star mass we adopted Gaussian priors of $M_{\mathrm{pri}} = 0.1641 \pm 0.0041\;M_{\odot}$ for J2043 and $M_{\mathrm{pri}} = 0.1408 \pm 0.0034\;M_{\odot}$ for J1534, obtained in Section \ref{sec:stellar_prop}. All other priors follow the defaults described in \citet{orvara}. The \texttt{orvara} sampler was run with 100 walkers, 20 temperatures, and 200{,}000 steps per walker; the posterior chains were thinned by a factor of 200, and the first half of each chain was discarded as burn-in.
We assessed convergence following \citet{An2025_hatp11}. Because the \texttt{ptemcee} walkers are coupled through ensemble proposals and swaps between temperatures, they are not the independent chains assumed by the Gelman--Rubin statistic \citep{Gelman_Rubin1992}. We therefore examined the coldest chain parameter by parameter, verifying that the walker distributions and the log-posterior stabilize well before the end of the discarded burn-in (within the first $\sim$25{,}000 steps for both targets). We also compared the retained chain length with the integrated autocorrelation length. For both J2043 and J1534, the autocorrelation length of the walker-averaged chain, which accounts for correlations between walkers, is $\lesssim$41 thinned steps for every parameter, so the 500 retained thinned steps per walker across 100 walkers provide $\gtrsim$10$^{3}$ quasi-independent posterior samples per parameter.

Because neither system has relative astrometry from NIRC2 (Section~\ref{sec: NIRC2}), the inclination posterior is bimodal for both J2043 B and J1534 B. We report the prograde ($i < 90^{\circ}$) solution throughout; the retrograde solution yields virtually identical parameters aside from the inclination and longitude of the ascending node. For a discussion of the prograde--retrograde degeneracy in astrometric orbit fits, see \citet{An2025} and \citet{An2025_hatp11}.

\begin{figure*}
    \centering
    \includegraphics[width=0.9\textwidth]{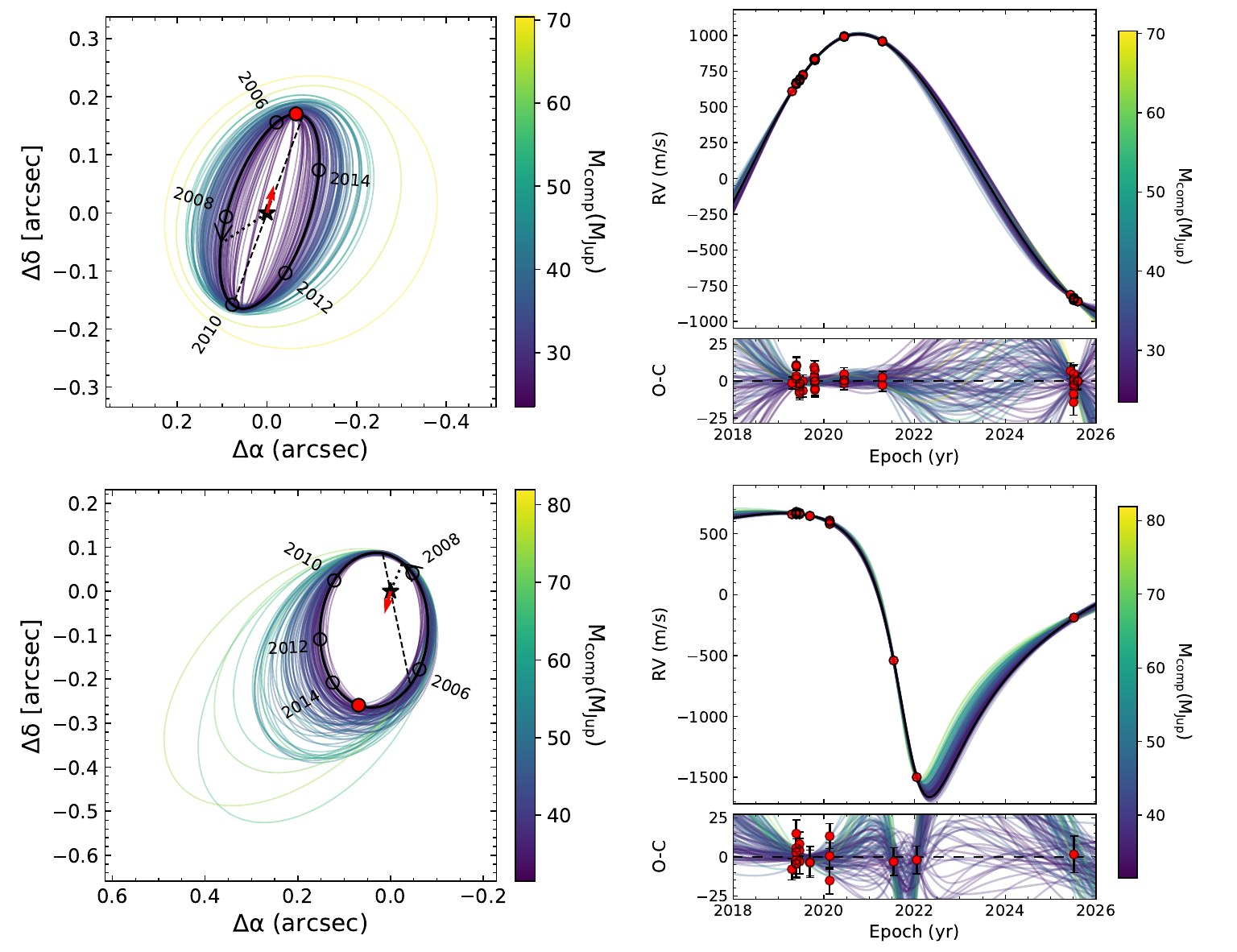}
    \caption{\textit{Top left:} Relative astrometric orbit of J2043 B projected onto
    the sky plane, shown for the prograde mode. The red arrow, anchored at the
    position of the host star, indicates the direction of the \textit{Gaia} DR3
    astrometric acceleration; its length is set to a fixed fraction of the plotted
    orbit and therefore conveys no information about the magnitude of the
    acceleration. The red circle marks the predicted position of the companion on the
    maximum-likelihood orbit at the \textit{Gaia} DR3 reference epoch 2016.0.
    Individual orbit draws from the posterior are color-coded by derived companion
    mass $M_{\rm comp}$. The thick black curve shows the maximum-likelihood orbit;
    the star symbol marks the position of the host star. Open circles along the orbit
    mark the predicted companion position at two-year intervals from 2006 to 2014.
    \textit{Top right:} RV curve of J2043. Posterior orbit draws are color-coded by
    $M_{\rm comp}$ as in the left panel, with the maximum-likelihood orbit shown as a
    thick black curve. Red filled circles denote the IRD RV measurements. The lower
    panel shows observed-minus-computed (O$-$C) residuals relative to the
    maximum-likelihood orbit, with the dashed horizontal line marking zero residual.
    \textit{Bottom panels:} Same as the top panels, but for J1534 B.}
    \label{fig:astrometry_rv_J2043_J1534}
\end{figure*}

The joint orbital fits, combining radial velocities and \textit{Gaia}
astrometric accelerations, yield dynamical masses and orbits for both companions. The RV residuals for both systems are centered around zero with no systematic trends (as shown in Figure \ref{fig:astrometry_rv_J2043_J1534}), indicating no evidence for additional companions above the level of the measurement scatter over the observed baseline. 

\begin{figure*}
    \centering
    \includegraphics[width=0.9\textwidth]{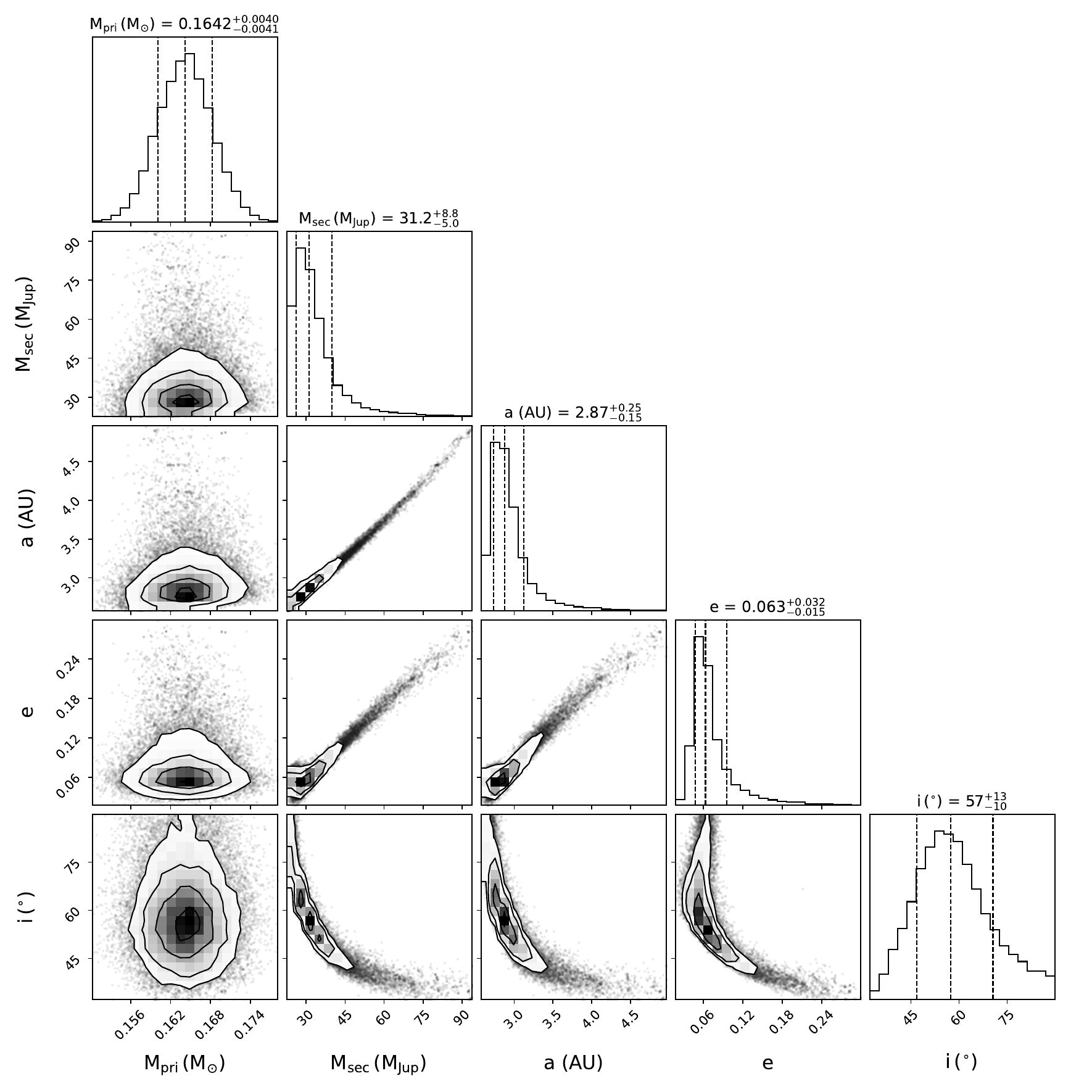}
    \caption{Corner plot of the orbital posteriors from the joint
    RV\,+\,\textit{Gaia}-acceleration fit for J2043 B (prograde mode). The five parameters shown are primary mass $M_{\rm pri}$, companion mass $M_{\rm sec}$, semimajor axis $a$, eccentricity $e$, and inclination $i$. Dashed vertical lines in the marginalized histograms indicate the median and 16th/84th percentile credible intervals.}
    \label{fig:cornerJ2043}
\end{figure*}

\begin{figure*}
    \centering
    \includegraphics[width=0.9\textwidth]{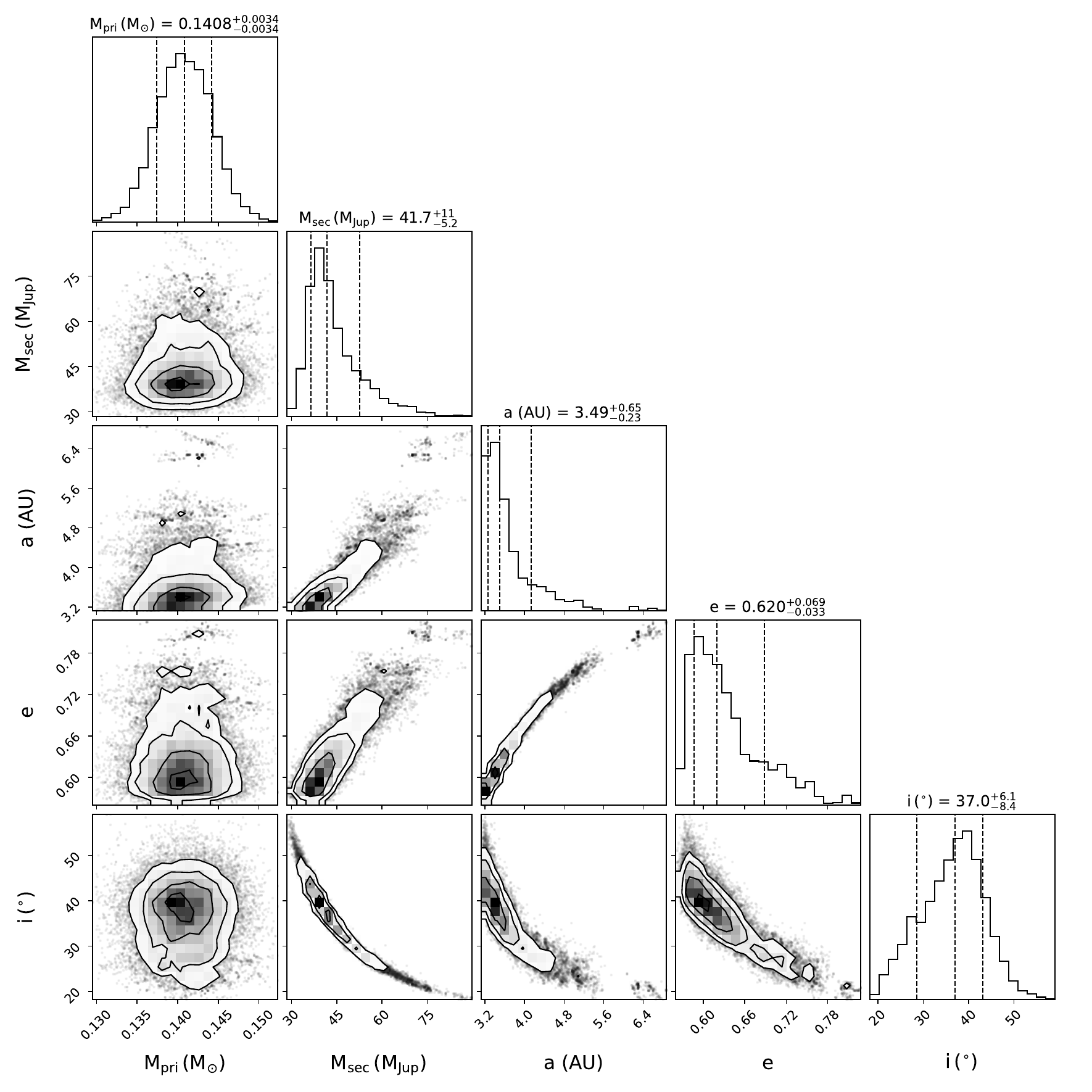}
    \caption{Corner plot of the orbital posteriors from the joint
    RV\,+\,\textit{Gaia}-acceleration fit for J1534 B (prograde mode). The five parameters shown are primary mass $M_{\rm pri}$, companion mass $M_{\rm sec}$, semimajor axis $a$, eccentricity $e$, and inclination $i$. Dashed vertical lines in the marginalized histograms indicate the median and 16th/84th percentile credible intervals.}
    \label{fig:cornerJ1534}
\end{figure*}

For J2043 B, we find a primary mass of ${0.1642}_{-0.0041}^{+0.0040}$~$M_{\odot}$, a brown-dwarf companion mass of ${31.2}_{-5.0}^{+8.8}$~$M_{\rm Jup}$, and an orbital semimajor axis of ${2.87}_{-0.15}^{+0.25}$~au with a period of ${11.06}_{-0.70}^{+1.2}$~yr. The orbit is nearly circular, with an eccentricity of ${0.063}_{-0.015}^{+0.032}$. For J1534 B, the fit yields a primary mass of ${0.1408}_{-0.0034}^{+0.0034}$~$M_{\odot}$, a companion mass of ${41.7}_{-5.2}^{+11}$~$M_{\rm Jup}$, a semimajor axis of ${3.49}_{-0.23}^{+0.65}$~au, and a period of ${15.4}_{-1.3}^{+3.9}$~yr. In contrast to J2043 B, the orbit of J1534 B is significantly eccentric, with $e = {0.620}_{-0.033}^{+0.069}$. Table~\ref{tab:orbital_parameters} presents the full posterior summaries from the \texttt{orvara} fits for both systems. Figures~\ref{fig:cornerJ2043} and~\ref{fig:cornerJ1534} present the corner plots of the orbital posteriors for the prograde mode. Figure~\ref{fig:astrometry_rv_J2043_J1534} shows, in the left panels, the relative orbits projected onto the sky plane for prograde mode, color coded by derived companion mass; the right panels display RV curves drawn from random samplings of the posteriors, overplotted with the IRD data, likewise color-coded by companion mass.

\begin{table}
  \centering
  \caption{Orbital Parameters of the J2043 and J1534 Systems}
  \label{tab:orbital_parameters}
  \begin{tabular}{lcc}
    \hline
    Parameter & J2043 B & J1534 B \\
    \hline\hline
    Jitter [m\,s$^{-1}$]                & ${3.9}_{-1.1}^{+1.1}$          & ${6.2}_{-2.2}^{+2.6}$          \\
    $M_{\rm pri}$ [$M_{\odot}$]          & ${0.1642}_{-0.0041}^{+0.0040}$ & ${0.1408}_{-0.0034}^{+0.0034}$ \\
    $M_{\rm sec}$ [$M_{\rm Jup}$]        & ${31.2}_{-5.0}^{+8.8}$         & ${41.7}_{-5.2}^{+11}$          \\
    $a$ [au]                             & ${2.87}_{-0.15}^{+0.25}$       & ${3.49}_{-0.23}^{+0.65}$       \\
    Inclination [deg]                    & ${57}_{-10}^{+13}$             & ${37.0}_{-8.4}^{+6.1}$         \\
    Ascending node [deg]                 & ${151.1}_{-13}^{+8.2}$         & ${188.1}_{-6.1}^{+5.3}$        \\
    Mean longitude [deg]                 & ${69}_{-57}^{+280}$            & ${217}_{-27}^{+55}$            \\
    Period [yr]                          & ${11.06}_{-0.70}^{+1.2}$       & ${15.4}_{-1.3}^{+3.9}$         \\
    Argument of periastron [deg]         & ${315}_{-41}^{+27}$            & ${138.0}_{-1.0}^{+1.2}$        \\
    Eccentricity                         & ${0.063}_{-0.015}^{+0.032}$    & ${0.620}_{-0.033}^{+0.069}$    \\
    Semimajor axis [mas]                 & ${186.6}_{-9.5}^{+16}$         & ${204}_{-13}^{+38}$            \\
    $T_0$ [JD]                           & ${2458676}_{-382}^{+274}$      & ${2459549}_{-15}^{+12}$        \\
    Mass ratio                           & ${0.181}_{-0.029}^{+0.050}$    & ${0.283}_{-0.035}^{+0.075}$    \\
    \hline
  \end{tabular}
\end{table}

\subsection{Keck/NIRC2 High-contrast imaging} \label{sec: NIRC2}

\begin{figure}
    \centering
    \includegraphics[width=\linewidth]{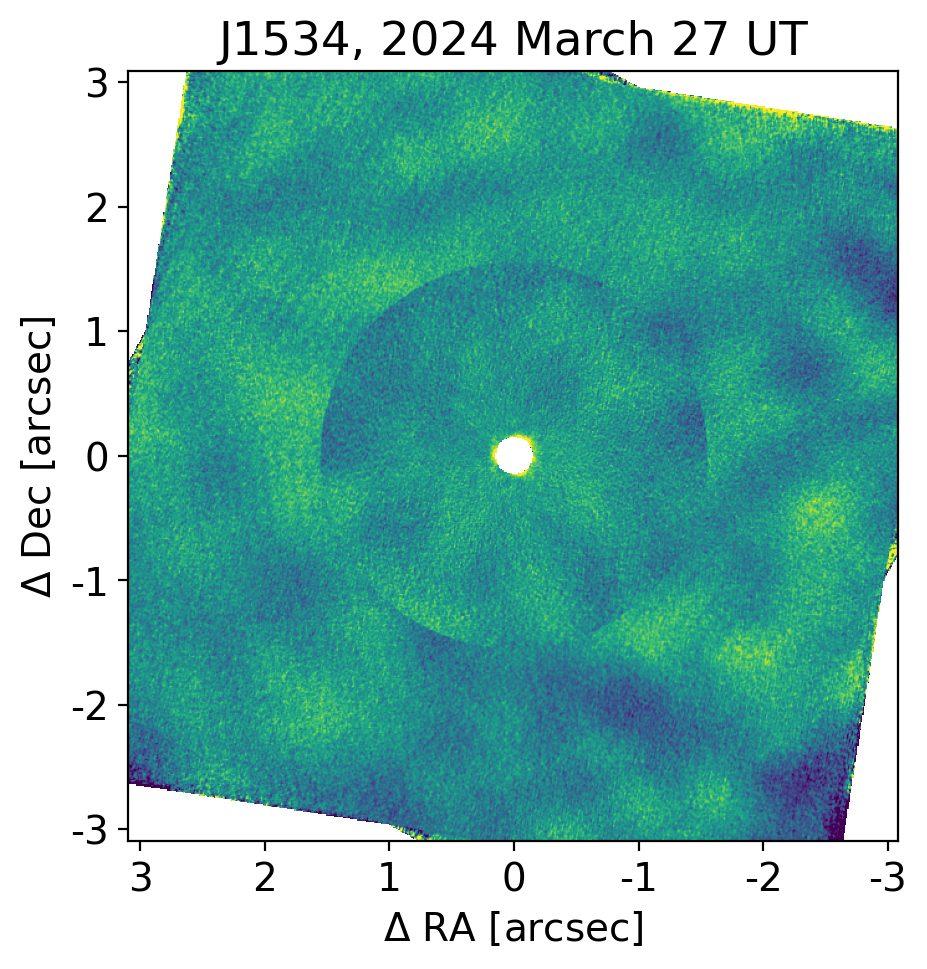}
    \caption{Post-processed image of the J1534 Keck/NIRC2 data (KL=10 in {\tt pyklip}). The central star is masked by the algorithm. North is faced up and East is to the left.}
    \label{fig: NIRC2 J1534}
\end{figure}

Figure~\ref{fig: NIRC2 J1534} presents the post-processed result of the J1534 NIRC2 data set. We did not find any significant sources within $\rho\sim3''$.
We therefore calculated detection limits as contrast curves by calculating noise as the standard deviation of annulus areas at different separations. 
We also injected fake sources at various separations and position angles and reran the post-processing algorithms, and then estimated the attenuation ratios at each fake source, providing the attenuation-ratio radial profile. This corresponds to throughput loss caused by the ADI post-processing and we corrected it for the final contrast curves.

\begin{figure*}
    \centering
    \includegraphics[width=0.95\textwidth]{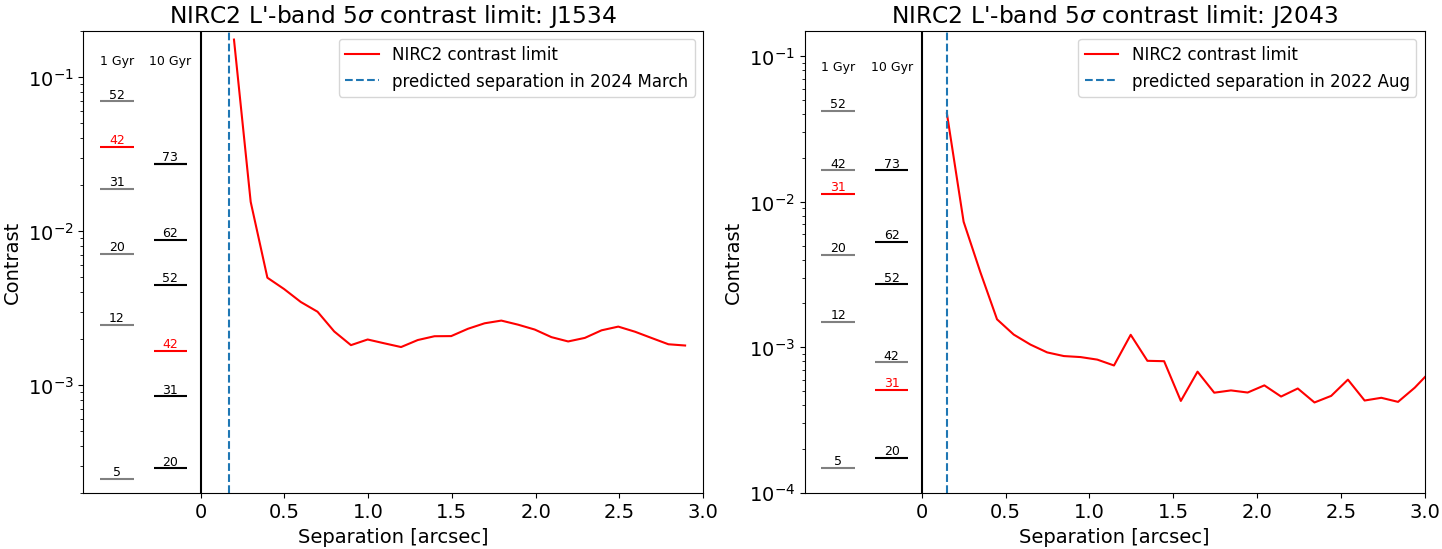}
\caption{5$\sigma$ contrast curves for the J1534 (left) and J2043 (right) data sets. The predicted separations from the orbital fitting (Section~\ref{sec:orbit_fit}) are indicated by the vertical dashed lines. The converted mass with the COND03 evolutionary model \citep{Baraffe2003_COND03} at two ages (1~Gyr: gray, 10~Gyr: black) is indicated at the left of each panel with the ${\rm M_{\rm Jup}}$ unit. In each converted-mass plot, the dynamical mass estimated by orbital fitting is highlighted in red.}
\label{fig: contrast limits}
\end{figure*}

Figure~\ref{fig: contrast limits} shows 5$\sigma$ contrast curves for the J1534 (left) and J2043 (right) data sets, respectively. For the J2043 data, we calculated the contrast curve using the same ADI reduction configurations as \cite{Uyama_2023_IRDCompanion}.
The vertical dashed lines represent the predicted separations of each companion from orbital fitting (Section~\ref{sec:orbit_fit}). 
Given the converted mass with an COND03 evolutionary model \citep{Baraffe2003_COND03} assuming 1 and 10~Gyr in the left of each panel, the orbital fitting results are consistent with the NIRC2 non-detections of J1534 B and J2043 B.

\section{Discussion}
\subsection{The Brown Dwarf Desert around M Dwarfs}
\begin{figure}
\includegraphics[width=\linewidth]{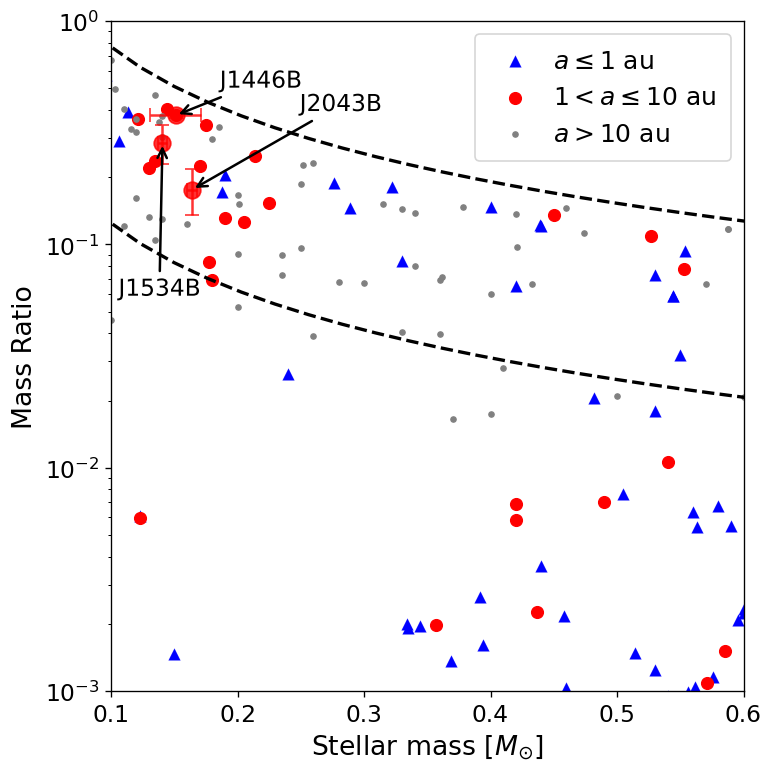}
\caption{Mass ratio plotted against host star mass for planetary and brown dwarf companions (\url{http://exoplanet.eu/}). 
The labeled objects (J1446B, J1534 B, J2043 B) are the discovered brown dwarf companions from the IRD-SSP survey combining \textit{Gaia} DR3 proper motion accelerations \citep[][and this study]{Uyama2025_J1446}.
Companions with semimajor axes smaller than 1 au are shown as blue triangles, those with semimajor axes of 1--10 au as red circles, and those beyond 10 au as gray dots.
The dashed lines indicate the mass range of brown dwarfs (13--80 $M_{\rm Jup}$).
Planets detected by microlensing, for which only projected separations are available, are excluded.}
\label{fig:ms_q}
\end{figure}

With semimajor axes of $\sim$ 3.5 au and $\sim$ 2.9 au, J1534 B and J2043 B lie within the so-called brown dwarf desert (1--10 au) around solar-type stars \citep[e.g.,][]{Unger2023}.
When focusing on brown dwarfs orbiting M-type stars within the classical brown dwarf desert, 14 brown dwarf companions have been identified around late-type M dwarfs (0.1--0.3 $M_\odot$), including J1534 B and J2043 B\footnote{2MASS J2206-2047 B \citep{Konopacky2010}, GJ 1245A B, GJ 747 B \citep{Salama2021}, GJ 22B B \citep{Docobo2008}, GJ 802 B \citep{Lloyd2006}, LSPM J1446 B \citep{Uyama2025_J1446}, LSPM J1657+2448 B \citep{Stevenson2023}, Sz 76 B, Sz 84 B, Sz 100 B, and 2MASS J1610-3922 B \citep{Vioque2026}}, as shown in Figure~\ref{fig:ms_q}.
In contrast, three brown dwarf companions, GJ 912 B \citep{Baroch2021}, GJ 3629 B \citep{Bowler2015}, and GJ 4001 B \citep{Mignon2024}, are known around early-type M dwarfs (0.3--0.6 $M_\odot$) in the same orbital region.
Although the smaller of known companions around early-type M dwarfs may be partly attributed to observational biases, the brown dwarf desert may extend into the regime of early-M type dwarfs.
On the other hand, the relatively large number of systems around late-type M dwarfs indicates that brown dwarfs are comparatively common in the classical brown dwarf desert for these stars.

Based on microlensing observations, \citet{Zhang_2025} suggested that the brown dwarf desert may depend on the mass ratio between the companion and the host star rather than the absolute companion mass.
According to their results, the deficit at projected separations of 1--5 au occurs at mass ratios of $q = 0.02-0.05$, which correspond to companion masses of approximately 4--10 $M_{\rm Jup}$ for late-M dwarfs.
Because microlensing measurements provide projected separations rather than true semi-major axes, a direct comparison with our systems is not straightforward.
Nevertheless, all 14 brown dwarf companions around late-type M dwarfs described above have mass ratios above this range, including J1534 B and J2043 B with $q\sim0.28$ and $0.18$, respectively.
Their existence at separations of a few au is therefore consistent with this interpretation.
\subsection{Orbital Eccentricities}
J1534 B and J2043 B have similar host-star properties, companion masses, and orbital separations, but substantially different orbital eccentricities (e=0.620 and 0.063, respectively). 
Because tidal circularization is expected to be inefficient at separations of a few au, their present eccentricities may retain information about their formation and subsequent dynamical evolution.

The high mass ratios of the two systems ($q\simeq0.28$ and $0.18$) are more consistent with binary-like formation, potentially through disk or molecular-cloud fragmentation \citep{Bate2002,Kratter2010}. 
In numerical simulations of star formation, \citet{Bate2014} found that binaries formed through gravitational fragmentation can have a broad eccentricity distribution.
Observational studies further suggest that stellar binaries with separations of $\lesssim$100 au exhibit an approximately uniform eccentricity distribution \citep[e.g.,][]{Hwang2022}. 
A similarly broad distribution has recently been reported for brown dwarf companions with $M_{\rm sec}\gtrsim30\,M_{\rm Jup}$ around FGK stars \citep{Cui2026}.

\begin{figure}
\includegraphics[width=\linewidth]{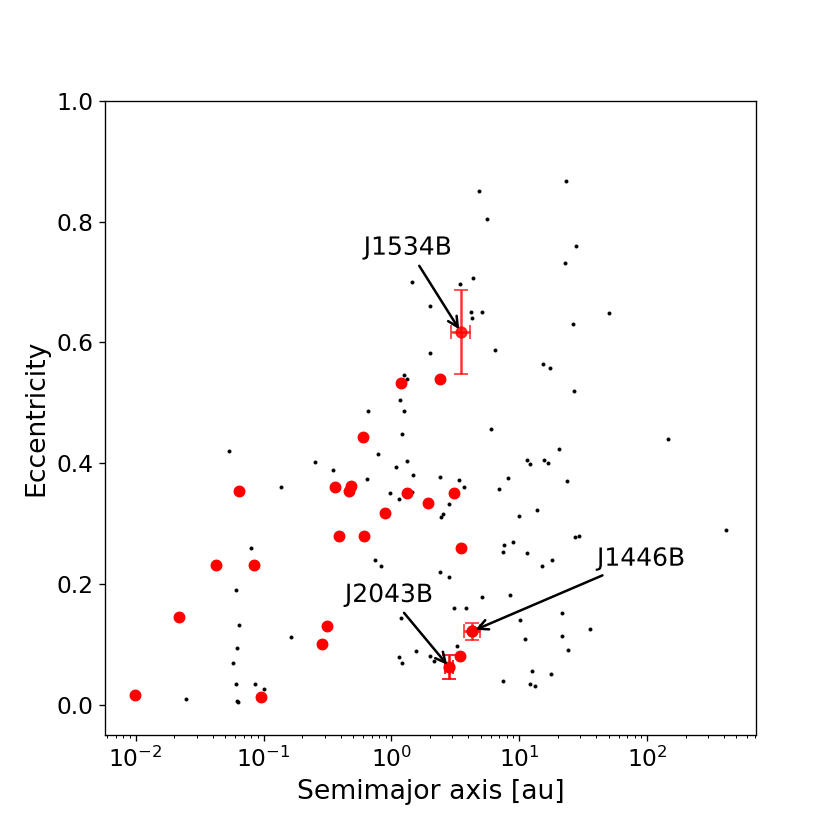}
\caption{Eccentricity as a function of semimajor axis for brown dwarf companions (\url{http://exoplanet.eu/}).
Only companions with masses of 13--80 $M_{\rm Jup}$ are included. 
Companions orbiting M-dwarf host stars ($M_\star < 0.6\,M_\odot$) are shown in red, while those around other host stars are shown in black.}
\label{fig:a_ecc}
\end{figure}

In this context, the large difference in eccentricity between J1534 B and J2043 B is not unusual among brown dwarf companions. 
As shown in Figure~\ref{fig:a_ecc}, brown dwarf companions around M dwarfs appear to exhibit an eccentricity distribution similar to that found around solar-type stars.

The high eccentricity of J1534 B could in principle have been produced by later dynamical excitation involving an additional companion.
Our direct-imaging observations show no clear evidence for an additional outer companion more massive than approximately $40\,M_{\rm Jup}$ over the probed separations, assuming an age of 10 Gyr.
As a first-order dynamical constraint, the mutual Hill radius stability criterion suggests that brown-dwarf-mass outer companions are unlikely to remain stable within $\sim50$ au, corresponding to approximately $3^{\prime\prime}$ at the distance of J1534.
The Kozai--Lidov timescale \citep[][]{Wu2007} is shorter than $\sim0.01$ Gyr for perturbers more massive than $\sim1\,M_{\rm Jup}$ within $\sim50$ au, so excitation by an undetected planetary-mass companion is not excluded on timescale grounds.
Taken together, the available data do not support excitation by a currently detectable massive outer companion.
However, excitation by a planetary-mass companion below the imaging detection limits, or by past dynamical interactions, cannot be ruled out.

\section{Summary}
We report the discoveries of J1534 B and J2043 B, two brown dwarf companions to late-type M dwarfs, through joint fits of long-term RV observations with IRD and \textit{Gaia} astrometric data.
This combination enables a robust determination of the companion masses by resolving the inclination degeneracy inherent to RV measurements, highlighting the effectiveness of RV-astrometry synergy for detecting substellar companions around low-mass stars.

J1534 B and J2043 B have semimajor axes of 3.49 and 2.87 au, respectively, within the orbital region corresponding to the classical brown dwarf desert around solar-type stars.
Although direct imaging with current instruments is likely challenging due to the small angular separation and the required contrast level, future telescopes (e.g., Extremely Large Telescopes) are expected to enable direct detection and further characterization of similar systems.

Placing discovered companions in the context of known brown dwarf companions to M dwarfs, we find that brown dwarfs in the 1--5 au region are more commonly detected around late-type M dwarfs than around early-type M dwarfs. 
This result supports recent suggestions that the brown dwarf desert depends on the mass ratio between the companion and the host star rather than on the absolute companion mass. 
The large eccentricity difference between J1534 B and J2043 B further suggests that brown dwarf companions around M dwarfs may exhibit an eccentricity distribution similar to that observed around solar-type stars.

Having demonstrated the power of combining \textit{Gaia} DR3 NSS accelerations with Subaru/IRD RV monitoring, we anticipate that \textit{Gaia} DR4 will open a broader discovery space for substellar companions around nearby M~dwarfs. The extended 66-month astrometric baseline, nearly double the 34-month span underlying DR3, sharpens the formal parallax and proper motion precision by a factor of $\sim\!\sqrt{2}$ and $\sim\!2\sqrt{2}$, respectively, directly improving sensitivity to the weak astrometric curvature that characterize companion with longer period. In addition, DR4 will release epoch-level astrometry for all sources for the first time, enabling full Keplerian orbit fitting for many systems that in DR3 could only be characterized through truncated Acc7 or Acc9 solutions. \citet{lammers_winn_2026}'s population forecast reinforces this anticipation: they predict of order $\sim$1900 new astrometric companions in DR4, dominated by giant planets on few-au orbits around GKM hosts, with masses and periods recovered at the tens-of-percent level. Taken together, these improvements should significantly increase the number of detectable companions and extend robust characterization to systems with longer orbital periods and lower masses than the range over which objects can be reliably identified with DR3.
Those new discoveries will serve as promising benchmark targets for follow-up characterization with existing and upcoming facilities, such as JWST and extremely large telescopes (ELTs), to better understand substellar objects and their formation pathways.

\begin{acknowledgements}
M.O. is supported by National Natural Science Foundation of China (grant No. 12273023).
J.W.X is grateful for support from the Heising-Simons Foundation 51 Pegasi b Fellowship (grant \#2025-5887). 
T.T. and M.K. are supported by JSPS KAKENHI Grant Number 24K07108.
J.K. is supported by JSPS KAKENHI Grant Number 24K07086.
M.T. is supported by JSPS KAKENHI Grant Number 24H00242.
This work is partly supported by JSPS KAKENHI Grant Numbers JP24H00017, JP25K24620, JP26H01402, and JP26K00755.
The development and operation of IRD were supported by JSPS KAKENHI Grant Nos. 18H05442, 15H02063, and 22000005, and Astrobilogy Center (ABC) of NINS. 

This research is based on data collected at the Subaru Telescope, which is operated by the National Astronomical Observatory of Japan. Data analysis was in part carried out on the Multi-wavelength Data Analysis System operated by the Astronomy Data Center (ADC), National Astronomical Observatory of Japan.
Part of data presented herein were obtained at the W. M. Keck Observatory, which is operated as a scientific partnership among the California Institute of Technology, the University of California and the National Aeronautics and Space Administration. The Observatory was made possible by the generous financial support of the W. M. Keck Foundation. This research has made use of the Keck Observatory Archive (KOA), which is operated by the W. M. Keck Observatory and the NASA Exoplanet Science Institute (NExScI), under contract with the National Aeronautics and Space Administration. 
The authors wish to recognize and acknowledge the very significant cultural role and reverence that the summit of Maunakea has always had within the indigenous Hawaiian community. We are most fortunate to have the opportunity to conduct observations from this mountain.

This work has made use of data from the European Space Agency (ESA) mission
{\it Gaia} (\url{https://www.cosmos.esa.int/gaia}), processed by the {\it Gaia}
Data Processing and Analysis Consortium (DPAC,
\url{https://www.cosmos.esa.int/web/gaia/dpac/consortium}). Funding for the DPAC has been provided by national institutions, in particular the institutions participating in the {\it Gaia} Multilateral Agreement.
This research has made use of the SVO Filter Profile Service "Carlos Rodrigo", funded by MCIN/AEI/10.13039/501100011033/ through grant PID2023-146210NB-I00.
This publication makes use of data products from the Two Micron All Sky Survey \citep{Skrutskie_2003_2MASS_DOI}, which is a joint project of the University of Massachusetts and the Infrared Processing and Analysis Center/California Institute of Technology, funded by the National Aeronautics and Space Administration and the National Science Foundation.
This research has made use of the following online services: NASA's Astrophysics Data System (ADS) Bibliographic Services and the SIMBAD database, operated at CDS, Strasbourg, France, the Spanish Virtual Observatory (\url{https://svo.cab.inta-csic.es}) project funded by MCIN/AEI/10.13039/501100011033 through grant PID2023-146210NB-I00. 
This research has made use of data obtained from the portal exoplanet.eu (\url{http://exoplanet.eu/}) of The Extrasolar Planets Encyclopaedia.

The authors verified all outputs generated by generative AI tools, which were used in part to refine the manuscript text and assist in developing codes for the analysis.

\facility{Keck:II (NIRC2), the Subaru Telescope (IRD)}
\software{\texttt{astropy}: \citet{astropy_2013,astropy_2018,astropy_2022}, 
\texttt{PyAstronomy}: \url{https://github.com/sczesla/PyAstronomy}, 
{\tt astroquery}: \cite{Ginsburg_2019AJ_pyastronomy}, 
{\tt corner}: \cite{corner}, {\tt emcee}: \citet{2013PASP..125..306F}, {\tt IRAF}: \citet{Tody_IRAF_1986, Tody_1993_IRAF}, {\tt IRD RV-measurement pipeline}: \citet{Hirano_2020_IRDPipeline}, \texttt{orvara}: \citet{orvara,An2026_nss}, \texttt{matplotlib}: \citet{Hunter_2007}, {\tt numpy}: \citet{van_der_Walt_2011_numpy}, \texttt{scipy}: \citet{Virtanen_2020_scipy}, \texttt{pandas}: \citet{McKinney_2010_PANSAS}, {\tt pyklip}: \citet{pyKLIP}}

\end{acknowledgements}

\bibliographystyle{aasjournalv7}
\bibliography{reference}

\end{document}